\documentclass[10pt,twocolumn,prl,aps,amssymb,amsmath,amsthm,tightenlines]{revtex4}

\usepackage{amssymb}
\usepackage{amsmath}
\usepackage{amsfonts}
\usepackage{amsbsy}
\usepackage{amstext}
\usepackage{dsfont}
\usepackage{graphicx}
\usepackage[caption = false]{subfig}
\usepackage{floatrow}
\usepackage{amsmath,amssymb,amsthm,mathtools}
\newcommand{\half}{\mbox{$\textstyle \frac{1}{2}$}}

\newcommand{\re}{\mbox{$\rm e$}}
\newcommand{\ri}{\mbox{$\rm i$}}
\newcommand{\rd}{\mbox{$\rm d$}}
\begin{document} 

\title{Zeta annihilation operator on phase space and the Riemann zeros}

\author{Dorje C. Brody$^{1,2}$}

\affiliation{
$^{1}$School of Mathematics and Physics, University of Surrey, Guildford GU2 7XH, UK \\ 
$^{2}$Department of Mathematics, Imperial College London, London SW7 2BZ, UK  
}

\begin{abstract}
\noindent 
The spectral approach to the Riemann hypothesis, whereby one attempts to establish its 
validity by proving the reality of the eigenvalues of an operator on Hilbert space, is known as the Hilbert-P\'olya programme. This programme typically suffers from the problem that once the quantisation condition is imposed, eigenfunctions associated with nontrivial zeros of the zeta function off the critical line, if they existed, are taken outside of the Hilbert space. Hence even if the reality of the eigenvalues in that Hilbert space is established, the result offers little information on the validity of the Riemann hypothesis. Here, an alternative formulation that does not suffer from this problem is developed, based on the Hilbert space of entire functions over the classical phase space viewed as a complex plane. A quantisation condition is found such that the Riemann hypothesis holds if and only if a PT-symmetric Hamiltonian on a closed Hilbert subspace spanned by coherent states centred at nontrivial zeros of the zeta function has real eigenvalues.  
\end{abstract}

\maketitle
 
\noindent 
The Riemann hypothesis --- which is now supposed to have been established using 
large language models \cite{Alpöge2026} --- asserts that the nontrivial zeros of the 
zeta function, for which $\zeta(s)=0$, lie on the critical line $s_n=\frac{1}{2}+
\ri\lambda_n$ with $\lambda_n$ real \cite{Riemann1859,Edwards1974}. One of the 
approaches that has been explored by numerous authors is known as the 
Hilbert-P\'olya programme. The idea is to construct an operator ${\hat H}$, along 
with a boundary condition on Hilbert space, whose eigenvalues $\{\lambda_n\}$ are 
such that $\zeta(\frac{1}{2}+\ri\lambda_n)=0$, i.e. they correspond to the nontrivial 
zeros of the zeta function. Then by proving that ${\hat H}$ is self adjoint, it appears 
that one can establish the Riemann hypothesis. 

It was observed in \cite{BenderBrody2018}, however, that this approach may well 
be futile because for a typical such operator ${\hat H}$, an eigenfunction corresponding 
to a \textit{complex} eigenvalue $\lambda_n$ satisfying $\zeta(\frac{1}{2}+
\ri\lambda_n)=0$, if there is one, does not belong to the Hilbert space. 
Hence the self adjointness of ${\hat H}$ in a Hilbert space for which the 
nontrivial zeros off the critical line are excluded, even if proven rigorously, 
will not enable us to infer whether 
there is any such zero. It follows that the self adjointness of ${\hat H}$ considered 
for instance in 
\cite{BerryKeating1999,Connes1999,Srednicki2011,Kuipers2014,
BBM2017,DasKalauni2019,Sierra2019} 
will only establish the fact that its eigenvalues correspond to the nontrivial zeros on 
the critical line, and one learns very little about the existence of 
nontrivial zeros off the critical line. 

An alternative approach to study properties of the zeta function was suggested in 
\cite{Brody2018,BenderBrody2019} whereby instead of seeking an operator 
${\hat H}$ whose eigenvalues give rise to the zeta zeros, one investigates 
properties of operator-valued zeta function $\zeta({\hat H})$ for some operator 
${\hat H}$ (this idea was already envisaged in \cite{BerryKeating1999}). For 
example, by letting ${\hat H}=({\hat x}{\hat p}+{\hat p}{\hat x})/2$ be the 
``Berry-Keating'' Hamiltonian and considering the action of $\zeta({\hat H})$ on 
trigonometric functions, one can determine the trivial zeros of $\zeta(s)$ without 
an explicit use of analytic continuation \cite{BenderBrody2019}. The analysis of 
operator-valued zeta functions on the Hilbert space of square-integrable functions 
over the real line, while illuminating, involves several obstructive technical and 
analytical pathologies. These include restrictions arising from divergent Taylor 
series, domain issues of operator-valued zeta functions, and the lack of 
reproducing kernel. All of these issues, however, disappear if one works with the 
Hilbert space of square-integrable entire functions over the corresponding 
classical phase space, when phase space is viewed as a complex plane 
(known as the Bargmann space \cite{Bargmann1961}). 

The purpose of the present paper is to explore the action of an operator-valued 
zeta function on the Hilbert space of entire functions over the phase space, and 
use this to construct a Hamiltonian ${\hat H}$ such that the reality of the 
eigenvalues of ${\hat H}$ will establish the Riemann hypothesis, without the 
above-indicated analytical pathologies. The result here implies that we have a 
concrete example to show that the validity of the Riemann hypothesis implies 
the validity of the so-called Hilbert-P\'olya conjecture. The paper is organised as 
follows. We begin by explaining the machineries of the Bargmann space through 
the example of a quantum harmonic oscillator, for the benefit of readers less 
acquainted with this formulation. We then consider a closed subspace of this 
Hilbert space spanned by the totality of coherent states centred at nontrivial 
zeros of the zeta function on the classical phase space. On this space, we 
show that the eigenvalues $\{E_n\}$ of the ``annihilation'' Hamiltonian 
${\hat H}={\hat a}$ are such that $\frac{1}{2}+\ri E_n$ are the nontrivial zeros of 
the zeta function. The eigenfunctions of ${\hat H}$, although complete, are not 
orthogonal under the conventional inner product. It is shown, nevertheless, that 
the existence of a bounded ``metric'' operator 
\cite{Mostafazadeh2002b,BenderBrodyJones2002,Brody2013} would 
establish the Riemann hypothesis. Ideas for constructing such a metric 
operator is explored, which shows the implication of the Riemann hypothesis 
on the Hilbert-P\'olya conjecture. 

We begin by considering the so-called ``holomorphic'' formulation of standard 
nonrelativistic quantum mechanics, a concept introduced by Bargmann 
\cite{Bargmann1961} but presented here slightly differently. Our consideration 
involves two distinct Hilbert spaces, which we shall call ${\cal H}_{\mathds R}$ 
and ${\cal H}_{\mathds C}$, where ${\cal H}_{\mathds R}$ is the ``usual'' 
quantum-mechanical Hilbert space of square-integrable functions over the real 
line, and ${\cal H}_{\mathds C}$ is the Hilbert space of entire functions over 
the complex plane, square-integrable with respect to a Gaussian measure 
$\rd\mu(z)=\pi^{-1}\re^{-{\bar z}{z}}\, \rd x\,\rd p$ with $z=(x+\ri p)/\sqrt{2}$. 
Let $\{\phi_n(x)\}$ be a set of 
orthonormal basis elements of ${\cal H}_{\mathds R}$, and $\{\Phi_n(z)\}$ be 
those of ${\cal H}_{\mathds C}$. Let 
\begin{eqnarray}
U(z,x) = \sum_n \Phi_n(z) \, \overline{\phi_n(x)}  \, .  
\label{eq:1} 
\end{eqnarray} 
Then $U(z,x)$ defines a unitary map, called the Bargmann transform, from 
${\cal H}_{\mathds R}$ to ${\cal H}_{\mathds C}$. In particular, if 
\begin{eqnarray}
\psi(x) = \sum_n c_n \phi_n(x) , 
\end{eqnarray} 
then evidently 
\begin{eqnarray}
\Psi(z) = \int_{-\infty}^\infty U(z,x) \psi(x) \rd x = 
\sum_n c_n \Phi_n(z) .  
\end{eqnarray} 
The actions of $U$ and its adjoint $U^\dagger$ are therefore to generate a basis swap 
$\phi_n(x) \leftrightarrow \Phi_n(z)$. In particular, we observe that 
\begin{eqnarray}
K(z,{\bar w})=UU^\dagger = 
\sum_n \Phi_n(z) \overline{\Phi_n({w})} 
\label{eq:4} 
\end{eqnarray} 
defines the ``identity operator'', called the reproducing kernel of 
${\cal H}_{\mathds C}$, satisfying the condition 
\begin{eqnarray}
\int K(z,{\bar w}) \, \Psi(w) \, \rd\mu(w) = \Psi(z) 
\end{eqnarray} 
for any $\Psi(z)\in{\cal H}_{\mathds C}$. 

One reason for considering the map ${\cal H}_{\mathds R}\to 
{\cal H}_{\mathds C}$ is that resolution of the identity 
$\sum_n \phi_n(x)\, \overline{\phi_n(y)}$ on ${\cal H}_{\mathds R}$ is necessarily 
a divergent series, while the corresponding sum (\ref{eq:4}) on 
${\cal H}_{\mathds C}$ is convergent \cite{Bergman1970}. 
Similarly, if ${\hat H}$ is an 
observable with eigenvalues $E_n$ and eigenfunctions $\phi_n(x)$, then the 
spectral resolution $\sum_n E_n\, \phi_n(x)\, \overline{\phi_n(y)}$ of ${\hat H}$ 
is a divergent series. In contrast, the corresponding expression on 
${\cal H}_{\mathds C}$ is convergent. Of course, these divergent sums on 
${\cal H}_{\mathds R}$ can be 
regulated \cite{BBP2020} to make sense as distributions, but such mathematical 
technicality imposes an additional burden when studying properties of 
operator-valued zeta functions. In addition, the map clarifies the quantum-to-classical 
correspondence because the complex variable $z=(x+ip)/\sqrt{2}$ can be interpreted 
as representing a classical phase space coordinate. Another advantage in working 
with ${\cal H}_{\mathds C}$ is that every operator on Hilbert space admits an explicit 
function representation. 

To see further utilities of the complex method, consider the harmonic oscillator 
Hamiltonian ${\hat H}=\frac{1}{2}({\hat p}^2+{\hat x}^2)$. Taking 
\begin{eqnarray}
\Phi_n(z) = \frac{z^n}{\sqrt{n!}} 
\label{eq:6} 
\end{eqnarray} 
to be the standard orthonormal elements of ${\cal H}_{\mathds C}$ equipped with 
the Gaussian measure and using the harmonic oscillator eigenfunctions 
\begin{eqnarray}
\phi_{n}(x) = \frac{1}{\sqrt{2^{n}n!\sqrt{\pi}}}\, H_{n}(x)\, \re^{-\frac{1}{2}x^{2}}  
\label{eq:7} 
\end{eqnarray} 
for the orthonormal basis states of ${\cal H}_{\mathds R}$, we obtain from (\ref{eq:1}) 
the unitary map 
\begin{eqnarray}
U(z,x) = \left( \tfrac{1}{\pi}\right)^{1/4} 
\exp\left(-\half \left({z}^{2}-2\sqrt{2}{z} x +x^{2}  \right)\right)\, . 
\label{eq:8} 
\end{eqnarray} 
The Bergman reproducing kernel \cite{Bergman1970} is then given by 
\begin{eqnarray}
K(z,{\bar w})=\sum_n \Phi_n(z) \Phi_n({\bar w}) =\exp(z{\bar w}) \, . 
\end{eqnarray} 
Now, for a fixed $w$, the function $K(z,{\bar w})$ is holomorphic and square-integrable 
on ${\cal H}_{\mathds C}$. Further, it has the property that the value of any wave 
function $\Psi(z)$ in ${\cal H}_{\mathds C}$ at $z$ cannot exceed a constant multiple 
of $K(z,{\bar z})$. Hence for a fixed $w$, the kernel function $K(z,{\bar w})$ gives the 
most localised wave function over the phase space centred at $w=(q+ip)/\sqrt{2}$, and 
thus defines the coherent state. In other words, up to normalisation, $K(z,{\bar w})=
\re^{z{\bar w}}$ is the image of the harmonic oscillator coherent state centred at 
$w$ under the map $U$. 

The image under $U(z,x)$ of the harmonic oscillator Hamiltonian in 
${\cal H}_{\mathds C}$ can be worked out by performing a single Gaussian integration, 
with the result 
\begin{eqnarray}
H(z,{\bar w}) = \left({\bar w}z+\half\right)\,\re^{{\bar w}z} \, ,
\end{eqnarray} 
from which we obtain, by observing 
$\int \bar{w}\re^{\bar{w}z}\Psi(w)\,\rd\mu(w)=\partial_z\int \re^{\bar{w}z}\Psi(w)\,
\rd\mu(w)=\partial_z \Psi(z)$ for any $\Psi(z)\in{\cal H}_{\mathds C}$, the 
stationary-state Schr\"odinger equation
\begin{eqnarray}
z\frac{\rd}{\rd z} \Psi(z) = \left( E-\half\right) \Psi(z) . 
\end{eqnarray} 
The only holomorphic solutions are $\Psi(z) \propto z^n$ for some nonnegative 
integer $n$. It follows that $E-\frac{1}{2}=n$, and hence the normalised 
eigenfunctions are those of (\ref{eq:6}), and the energy eigenvalues are 
$E_n=n+\frac{1}{2}$. This formulation of quantisation condition is sometimes 
called the ``holomorphic quantisation''. We see therefore that the distributional 
subtleties can be dispensed with in this formulation; a feature that is 
useful in studying properties of the zeta annihilation operator on Hilbert space. 

With these preliminaries, we consider the action of the zeta annihilation operator 
$\zeta({\hat a})$ on ${\cal H}_{\mathds R}$. Mapping this operator to 
${\cal H}_{\mathds C}$ we obtain $\zeta(\partial_z)$. Our first observation is that 
the coherent state $\re^{sz}$ parameterised by $s\in{\mathds C}$, $s\neq1$, is 
an eigenstate of the zeta annihilation operator: 
\begin{eqnarray}
\zeta(\partial_z) \, \re^{{s}z} = \zeta({s})\, \re^{{s}z} . 
\end{eqnarray}
It follows that the \textit{kernel} of the operator $\zeta(\partial_z)$, that is, the set of functions 
in ${\cal H}_{\mathds C}$ that are annihilated by $\zeta(\partial_z)$, is given by the 
span of coherent states centred at the zeros of the Riemann zeta function. This kernel, 
however, is too large for our purpose because it includes nontrivial as well as trivial 
zeros of the zeta function. To eliminate the latter, we consider instead the 
operator-valued $\xi$-function $\xi(\partial_z)$, where $\xi(s)=\frac{1}{2}s(s-1)
\pi^{-s/2}\Gamma(s/2)\zeta(s)$. The kernel of $\xi(\partial_z)$ then consists of 
the closure of the linear span of coherent states centred at the nontrivial zeros 
(excluding trivial zeros). 

To proceed we find it convenient to shift the critical line $\mathrm{Re}(s)=1/2$ unitarily 
to the real axis. For this purpose we introduce the ``Weyl displacement'' operator 
\begin{eqnarray}
D(z,\bar{w}) = \re^{-\frac{1}{8}-\frac{1}{2}z+\left(z+\frac{1}{2}\right){\bar w}} \, ,
\end{eqnarray}
which is manifestly unitary: $\int D(z,\bar{u}) \overline{D(w,\bar{u})} \rd\mu(u) = 
K(z,{\bar w})$. The holomorphic representation of the operator $\partial_z$ on 
the other hand is $\langle w|\partial_z|z\rangle={\bar w}\,\re^{z{\bar w}}$, so we find that 
${\hat D}{\hat\partial}_z{\hat D}^\dagger=\partial_z+\frac{1}{2}$. Additionally, we apply 
the unitary phase-space rotation ${\hat R}=\exp(-\ri\pi z\partial_z/2)$, and obtain 
\begin{eqnarray}
({\hat R}{\hat D})\,\xi(\partial_z)\,({\hat R}{\hat D})^\dagger = \xi\!\left( \ri\partial_z + 
\half \right) \equiv \Xi(\partial_z) \, . 
\label{eq:14} 
\end{eqnarray} 
The kernel ${\cal K}\subset{\cal H}_{\mathds C}$ of ${\hat\Xi}=\Xi(\partial_z)$ is 
therefore spanned by the totality of coherent states $\re^{tz}$ for which $\Xi(t)=0$, 
i.e. for which $s=\frac{1}{2}+\ri t$ are the \textit{nontrivial} zeros of the zeta function. 
In particular, if the Riemann hypothesis holds true, then all those zeros lie on the 
real axis. 

We shall now restrict our analysis on the closed Hilbert subspace ${\cal K}$, and 
investigate properties of the Hamiltonian ${\hat H}=\partial_z$. This Hamiltonian 
can be viewed as a holomorphic-shift analogue of the Berry-Keating dilation 
Hamiltonian, because under the change of variable $u=\ln x$ we obtain ${\hat x}
{\hat p} = -\ri\partial_u$. Observe that the eigenstates of ${\hat H}$ on ${\cal K}$ are 
the nontrivial Riemann-zero coherent states: ${\hat H}\re^{tz} = t \, \re^{tz}$, with 
$\Xi(t)=0$. This follows because if $t$ were not a nontrivial zero, then $\re^{tz}$ 
does not belong to ${\cal K}$. The quantisation condition here arises from the 
global constraint $\Xi(t)=0$. Indeed, from Riemann's Fourier representation 
$\Xi(t)=\int_{-\infty}^\infty \phi(u) \, \re^{{\rm i}tu}\,\rd u$ with 
$\phi(u) = 2\sum_{n=1}^\infty \bigl(2\pi^2 n^4 \re^{9u/2} - 3\pi n^2 \re^{5u/2}\bigr)
\exp(-\pi n^2 \re^{2u})$ \cite{Titchmarsh1986}, 
we find that the relation $\Xi(\partial_z)\Psi(z)=0$ 
leads to the quantisation condition 
\begin{eqnarray}
\int_{-\infty}^\infty \phi(u) \Psi(z+u) \, \rd u = 0 
\end{eqnarray}
on the Hilbert space ${\cal K}$. 

The eigenvalues of the Hamiltonian ${\hat H}=\partial_z$ are given by $t_n=\ri(
\frac{1}{2}-s_n)$, 
so the Riemann hypothesis holds true if and only if ${\hat H}$ has entirely real 
eigenvalues. Of course, ${\hat H}$ is not Hermitian (self adjoint) with respect to 
the ambient Gaussian inner product on ${\cal H}_{\mathds C}$ or even on ${\cal K}$, 
because the eigenstates, while complete and minimal if the Riemann zeros are 
simple, are not orthogonal. Nevertheless, if there is an inner 
product one can construct on ${\cal K}$ with respect to which ${\hat H}$ can be 
shown to be Hermitian, then the Riemann hypothesis follows. To this end we remark 
first that ${\hat H}$ is symmetric under simultaneous parity and time reversal 
(it is PT-symmetric). This follows at once on account of the definitions ${\hat P}
\Psi(z)=\Psi(-z)$ and ${\hat T}\Psi(z)=\overline{\Psi(-\bar{z})}$ of the PT inversion 
under the rotation ${\hat R}$, 
from which it follows that $({\hat P}{\hat T}){\hat H}({\hat P}{\hat T})^{-1}={\hat H}$ 
and that $({\hat P}{\hat T})\Xi(\partial_z)({\hat P}{\hat T})^{-1}=\Xi(\partial_z)$. Hence 
the Hilbert space ${\cal K}$ is PT-invariant, and the eigenvalues of ${\hat H}$ are 
either real or else come in complex conjugate pairs. In particular, an unbroken PT 
symmetry implies the Riemann hypothesis. 

Summing up thus far, we have constructed a Hilbert space ${\cal K}$ given by 
the span of the totality of harmonic oscillator coherent states centred at the 
nontrivial zeros of the Riemann zeta function over the classical phase space. On 
this Hilbert space we identified a Hamiltonian ${\hat H}=\partial_z$ whose 
eigenvalues $t_n$ are such that $\frac{1}{2}+\ri t_n$ are the nontrivial zeros of 
the zeta function, importantly, including those off the critical line (if there are any). 
We have therefore overcome the constraint in the previous attempts whereby 
the eigenfunctions corresponding to the off-line nontrivial zeros are excluded 
from the Hilbert space \cite{BerryKeating1999,Connes1999,Srednicki2011,
Kuipers2014,BBM2017,DasKalauni2019,Sierra2019}. Further, all eigenstates of 
${\hat H}$ are normalisable, irrespective of the validity of the 
Riemann hypothesis, in contrast to the eigenstates of the Berry-Keating 
Hamiltonian \cite{BerryKeating1999} and its PT-symmetric extension 
\cite{BBM2017}. 

The validity of the Riemann hypothesis therefore follows from the reality of the 
eigenvalues of ${\hat H}$ on ${\cal K}$. As indicated above, ${\hat H}$ is not 
Hermitian in the larger Hilbert space ${\cal H}_{\mathds C}$, for we have 
$\langle w|\partial_z|z\rangle={\bar w}\,\re^{z{\bar w}}$ and hence 
$\langle w|\partial_z|z\rangle^\dagger= z\,\re^{z{\bar w}}$. That is, in operator 
form, $\partial_z^\dagger= z\neq\partial_z$ on ${\cal H}_{\mathds C}$. 
The same conclusion applies on ${\cal K}$. To see this, let us write 
${\cal K}^\perp$ for the orthogonal complement of ${\cal K}$ in 
${\cal H}_{\mathds C} = {\cal K}\oplus{\cal K}^\perp$, and ${\hat P}_{\cal K}$ 
the projector onto ${\cal K}\subset{\cal H}_{\mathds C}$. Then because 
${\hat H}=\partial_z$ maps a Riemann-zero coherent state to itself, we have 
${\hat P}_{\cal K}{\hat H}{\hat P}_{\cal K}={\hat H}$. However, multiplication by 
$z$ on an element of ${\cal K}$ takes it outside of ${\cal K}$. Hence 
to work out the adjoint of ${\hat H}$ on ${\cal K}$ we first determine the 
projection operator ${\hat P}_{\cal K}$. 

We begin by identifying the Hilbert space ${\cal K}^\perp$. 
An element $g(z)\in{\cal K}^\perp$ is 
necessarily orthogonal to a coherent state centred at a nontrivial zero, but any 
(not unit normalised) coherent state is a reproducing kernel of ${\cal H}_{\mathds C}$, 
so $\langle \re^{tz},g(z)\rangle = g({\bar t})$. It follows that $g(z)\in{\cal K}^\perp$ 
if and only if $g({\bar t})=0$ for every zero $z=t$ of $\Xi(z)$. In other words, elements 
of ${\cal K}^\perp$ are functions of the form $\Xi(z)\,h(z)$ such that $h(z)=g(z)/\Xi(z)$ 
is an entire function having removable singularities at every zero of $\Xi(z)$. Take 
any $f(z)\in{\cal H}_{\mathds C}$. Under the decomposition 
${\cal H}_{\mathds C} = {\cal K}\oplus{\cal K}^\perp$ we can write $f(z)=\Xi(z) h(z) + 
{\hat P}_{\cal K}f(z)$, so $\Xi(\partial_z) f(z) = \Xi(\partial_z) \Xi(z) h(z)$. 
Solving this for $h(z)$, noting that $\Xi(\partial_z) \Xi(z)$ is Hermitian and positive, 
we find $h(z)=(\Xi(\partial_z) \Xi(z))^{-1} \Xi(\partial_z) f(z)$. Substituting $h(z)$ in 
${\hat P}_{{\cal K}^\perp}f(z)=\Xi(z) h(z)$ we deduce that 
${\hat P}_{{\cal K}^\perp}=\Xi(z)(\Xi(\partial_z) \Xi(z))^{-1} \Xi(\partial_z)$, and 
hence that 
\begin{eqnarray}
{\hat P}_{\cal K} = {\mathbb I}-\Xi(z)(\Xi(\partial_z) \Xi(z))^{-1} \Xi(\partial_z) \, . 
\end{eqnarray}
The action of ${\hat H}^\dagger$ in ${\cal K}$ on a coherent state $\re^{tz}$ is 
therefore given by ${\hat P}_{\cal K}(z\,\re^{tz})$. 

One strategy for establishing the Riemann hypothesis therefore is to find a 
bounded ``metric'' operator ${\hat\eta}$ on ${\cal K}$ satisfying the condition that 
$\langle \re^{t_m z}, {\hat\eta}\,\re^{t_n z}\rangle=\delta_{mn}$ on ${\cal K}$ for all 
nontrivial zeros $t_n$, and hence the intertwining relation ${\hat H}^\dagger = 
{\hat\eta}{\hat H}{\hat\eta}^{-1}$ on ${\cal K}$. Finding such an operator may 
prove as challenging as proving the Riemann hypothesis using other methods. 
In what follows we outline one possible avenue towards finding such $\hat{\eta}$. 
To this end we consider the formulation of de Branges on a Hilbert space of 
entire functions \cite{deBranges1968}. We let $E(z)$ be an entire function 
satisfying $|E(x-\ri p)|<|E(x+\ri p)|$ for $p>0$, and define a Hilbert space 
${\cal H}_E$ of square-integrable functions endowed with the inner product  
\begin{eqnarray}
\langle F(t),G(t)\rangle_{\!E} = \int_{-\infty}^\infty 
\frac{\overline{F(t)}\,G(t)}{|E(t)|^2} \, \rd t 
\end{eqnarray} 
between $F(z)$ and $G(z)$ in ${\cal H}_E$. Writing $E(z)=A(z)-\ri B(z)$, where 
$A(z)$ and $B(z)$ are entire functions that are real for real $z$, we define 
\begin{eqnarray}
K_E(\bar{w},z) = \frac{B(z) \overline{A(w)} - A(z) \overline{B(w)}}{\pi(z-\bar{w})} \, . 
\end{eqnarray} 
Then for a fixed complex number $w$, $K_E(\bar{w},z)$ is an element of 
${\cal H}_E$ and acts as a reproducing kernel in the sense that $\langle 
K_E(\bar{w},t) , F(t) \rangle_{\!E} = F(w)$ for every $F(z)$ in ${\cal H}_E$. 

With these preliminaries, we set the operator ${\hat\eta}$ according to 
${\eta}(z,\bar{u})=K_E(z,\bar{u})$ for some choice of $E(z)$ and define the 
inner product by 
\begin{eqnarray}
\langle \Psi,\Phi\rangle_\eta = \iint_{{\mathds C}\times{\mathds C}} 
\overline{\Psi(z)}\, \eta(z,\bar{u})\, \Phi(u)\, \rd\mu(z) \, \rd\mu(u) \, . 
\label{eq:19} 
\end{eqnarray}
This inner product is defined over the whole of ${\cal H}_{\mathds C}$, not on 
${\cal K}$. However, for all $\Psi,\Phi\in{\cal K}$ and for the reduced metric 
operator ${\hat\eta}_{\cal K} = {\hat P}_{\cal K}\,{\hat\eta}_E\,{\hat P}_{\cal K}$ we 
have $\langle\Psi,{\hat\eta}_E\Phi\rangle_{{\cal H}_{\mathds C}} = 
\langle\Psi,{\hat\eta}_{\cal K}\Phi\rangle_{\cal K}$. Thus (\ref{eq:19}) defines an 
inner product over ${\cal K}$, with respect to which we compute the overlap of two 
coherent states $\re^{t_j z}, \re^{t_k z}\in{\cal K}$. Because (\ref{eq:19}) involves 
Gaussian integration over the whole of ${\cal H}_{\mathds C}$ for which a coherent 
state defines the reproducing kernel, we therefore deduce at once that 
\begin{eqnarray}
\langle \re^{t_k z}, {\hat\eta}_E\,\re^{t_j z} \rangle_{\mathcal{K}} 
= \frac{B(\bar{t}_k)A(t_j) - A(\bar{t}_k)B(t_j)}{\pi(\bar{t}_k - t_j)}. 
\end{eqnarray}
Now recall that $\{t_j\}$ are the nontrivial zeros of the zeta function. On the critical 
line, we have $t_j=\gamma_j$ with $\gamma_j\in{\mathds R}$, and the inner 
product simplifies to $(B(\gamma_k)A(\gamma_j)-A(\gamma_k)B(\gamma_j))/
\pi(\gamma_k-\gamma_j)$, which vanishes identically whenever $\gamma_j\neq 
\gamma_k$ are both zeros of $A(z)$. For $\gamma_j=\gamma_k=\gamma$, 
assuming that $A(t)=0$ for all nontrivial zeros of the zeta function, we fix 
$t_j=\gamma$ and let $t_k\to\gamma$. Using l'Hospital's rule we find that 
$\|\re^{\gamma z}\|_\eta^2=-A'(\gamma)B(\gamma)/\pi$, because 
$A(\gamma)=0$. Writing $E(\gamma)=A(\gamma)-\ri B(\gamma) = |E(\gamma)| 
\re^{-{\rm i}\varphi(\gamma)}$ for real $\gamma$, we have $\tan\varphi(\gamma) = 
B(\gamma)/A(\gamma)$. By differentiation we thus obtain $B'(\gamma) 
A(\gamma)-A'(\gamma)B(\gamma) = |E(\gamma)|^2 \varphi'(\gamma)$, but 
$\varphi'(\gamma)$ for real $\gamma$ is positive \cite{deBranges1968}, and 
hence $\|\re^{\gamma z}\|_\eta^2>0$. 

What about nontrivial zeros off the critical line? If there is a zero of 
$A(z)$ at $z=t_0=\gamma+\ri\delta$ with $\delta\neq0$, then 
${\bar t}_0=\gamma-\ri\delta$ is also a zero, but the two coherent states 
$\re^{t_0 z}$ and $\re^{{\bar t}_0 z}$ are not orthogonal with respect to the 
metric ${\hat\eta}_E$. Furthermore, we find that $\|\re^{t_0 z}\|_\eta^2
=0$, which is a contradiction because if the metric operator ${\hat\eta}$ 
existed then all nonzero states would have positive norms. It follows that the 
existence of the metric operator ${\hat\eta}_E$ fulfilling the desired properties 
implies the Riemann hypothesis. The key observation here is that such a 
metric operator can be constructed if there is a de~Branges kernel $E(z)$ 
with the property that $A(z)$ vanishes for all nontrivial zeros of the zeta 
function. One obvious choice then would be $A(z)=\Xi(z)$, but this does not 
fix $B(z)$, and hence $E(z)$. In this connection it is worth remarking that based 
on an entirely different analysis, de~Branges observed that the existence of a 
Hilbert space ${\cal H}_E$ of entire functions associated with the choice 
$E(z)=\xi(1-\ri z)$ would imply the Riemann hypothesis \cite{deBranges1994}, 
but it was subsequently shown that the choice $E(z)=\xi(1-\ri z)$ fails to satisfy 
the condition $|E(x-\ri p)|<|E(x+\ri p)|$ for $p>0$ \cite{ConreyLi2000}. 

The open challenge in the present formulation therefore is the identification of 
the de~Branges kernel $E(z)$ satisfying the required conditions. To this end we 
remark that the PT invariance of ${\hat H}$ is not sufficient to ensure the Riemann 
hypothesis. Indeed, it is possible to construct a generalised zeta function fulfilling 
PT symmetry but having nontrivial zeros off the critical line 
\cite{DavenportHeilbronn1936}. Therefore, it seems reasonable to expect that the 
construction of $E(z)$ should incorporate prime arithmetic in some form. 

We conclude by remarking that if we were to choose $B(z)=-\Xi'(z)$, and if the 
resulting $E(z)$ formed a de~Branges kernel, then ${\hat H}$ would be Hermitian in 
${\cal K}$ and the Riemann hypothesis follows. On the other hand, a theorem of 
Lagarias asserts that $E(z)=\Xi(z)+\ri\Xi'(z)$ is a de~Branges kernel if and only if 
the Riemann hypothesis holds \cite{Lagarias2006}. It follows that we have 
obtained a spectral derivation of the theorem of Lagarias. Conversely, if the 
language-model-based proof of the Riemann hypothesis is universally accepted, 
then it implies that our ``annihilation'' Hamiltonian ${\hat H}=\partial_z$, whose 
eigenvalues on ${\cal K}$ correspond to all the nontrivial zeros of the zeta 
function, is indeed self adjoint. Hence the validity of the Riemann hypothesis 
implies that we have a concrete example that establishes the so-called 
Hilbert-P\'olya conjecture.

\vspace{0.3cm} 
\noindent {\bf Acknowledgements} 
The author acknowledges support from the UKRI grant 6619. 
\vspace{0.5cm} 

\noindent 

%

\end{document}